\documentclass[aps,prd,twocolumn,nofootinbib,10pt]{revtex4-2}

\usepackage{amsmath,amssymb,mathtools,bm}
\usepackage{hyperref}
\hypersetup{pdftitle={Conditions and tests for separability of massless and massive Klein--Gordon equations in stationary and axisymmetric spacetimes},pdfauthor={Junji Jia},colorlinks=true,linkcolor=blue,citecolor=blue,urlcolor=blue}
\newtheorem{theorem}{Theorem}

\usepackage{allpurpose}
\begin{document}

\title{Conditions and tests for separability of massless and massive Klein--Gordon equations in circular stationary and axisymmetric spacetimes}

\author{Junji Jia}
\email[Corresponding author:~]{junjijia@whu.edu.cn}
	\affiliation{Department of Astronomy $\&$ MOE Key Laboratory of Artificial Micro- and Nano-structures, School of Physics, Wuhan University, Wuhan, 430072, China}
	
\date{\today}

\begin{abstract}
Separability of the minimally coupled Klein--Gordon (KG) equation reduces scalar-wave propagation to radial and angular ordinary differential equations, but stationarity and axisymmetry alone do not ensure it. Unlike the Hamilton--Jacobi equation, the full KG operator contains determinant-dependent first-derivative terms, and a nonzero scalar mass imposes an additional condition relative to the massless equation. We derive necessary-and-sufficient conditions for complete multiplicative separation of the KG equation in general four-dimensional circular stationary and axisymmetric spacetimes. For a massless field, there must exist a smooth nonvanishing multiplier $\Lambda(r,\theta)$ such that $\Lambda g^{rr}$ and $\Lambda g^{\theta\theta}$ depend on $r$ and $\theta$ separately, the $\Lambda$-weighted inverse components in the Killing sector are additively separable, and $\sqrt{-g}/\Lambda$ factorizes into radial and angular functions. The massive equation requires, in addition, that $\Lambda$ itself be additively separable. We cast these conditions as three mixed-derivative tests for the massless equation and one additional test for the massive equation, and provide explicit constructions of the separated equations and a general parametrization of the separable contravariant metric. Applying the procedure, we show that the rotating Einstein--AdS--SU($N$) nonlinear sigma-model black hole and the rotating Lorentzian wormhole spacetime admit separation for both massless and massive fields, whereas a radial conformal rescaling of Kerr--de Sitter with $\Omega=L/r$ separates for a massless but not a massive field. These local criteria require no asymptotic flatness, event horizon, or specified gravitational field equation, providing a direct metric-based test and clarifying when the mass term obstructs scalar-wave separability.
\end{abstract}

\keywords{Klein--Gordon equation, separability, stationary axisymmetric spacetimes, Hamilton--Jacobi equation, Kerr--de Sitter spacetime}

\maketitle

\section{Introduction}
\label{sec:intro}

Separability is one of the principal mechanisms by which wave propagation and particle dynamics in curved spacetime can be reduced to tractable ordinary differential equations. It turns a partial differential equation into radial and angular problems, permits the definition of separation constants, and supplies a route to spectral calculations and analytic approximations. In black-hole physics, these tools are used in the study of scalar scattering \citep{GlampedakisAndersson2001}, quasinormal modes \citep{Leaver1985,KonoplyaZhidenko2006}, superradiance \citep{Detweiler1980}, late-time behavior \citep{BarackOri1999,Barack2000}, and stability \citep{KonoplyaZhidenko2006}. They also support calculations of wave absorption and emission and provide efficient numerical boundary-value formulations \citep{Leaver1985,GlampedakisAndersson2001}. Related separability structures are relevant to geodesic motion \citep{Carter1968PR,Schmidt2002}, lensing \citep{KonoplyaZhidenko2021}, and the construction of high-frequency approximations \citep{DolanOttewill2009,YangEtAl2012}.

The foundational role of hidden symmetry in this subject is commonly associated with Carter's analysis of Hamilton--Jacobi (HJ) and wave equations in spacetimes with two commuting Killing vectors \citep{Carter1968CMP,Carter1968PR}. In the Kerr geometry, the additional separation constant is linked to a hidden symmetry and permits the reduction of geodesic and scalar-wave equations. Subsequent work identified broader separable classes and clarified the relation among St\"ackel structures, Killing tensors, and separability of natural differential operators; see, for example, \citep{BenentiFrancaviglia1979,FrolovKrtousKubiznak2017}. The same ideas extend beyond the asymptotically flat Kerr solution. Scalar-wave separability has been established for Kerr-(anti-)de Sitter (K(a)dS) geometries and their higher-dimensional analogues \citep{VasudevanStevens2005}, as well as for broader canonical families associated with hidden symmetries \citep{KrtousFrolovKubiznak2008,FrolovKrtousKubiznak2017}.

Separability of the scalar wave equation is not equivalent to separability of the HJ equation. The latter is a statement about a first-order equation for an action and is closely associated with integrability of geodesics. The minimally coupled KG equation is a second-order differential equation; its first-derivative terms depend on the metric determinant as well as on the inverse metric. Consequently, additive separability of the HJ equation does not, by itself, guarantee complete multiplicative separability of the KG equation. The Robertson condition and related St\"ackel theory make clear that the structure of the differential operator, not merely its principal symbol, matters for wave-equation separation \citep{Robertson1927,BenentiFrancaviglia1979}.

The massless and massive KG equations also need to be distinguished. The mass term introduces a scalar potential proportional to the metric-dependent multiplier used to put the wave equation into separated form. It can therefore obstruct separation even if the massless equation separates. This distinction is relevant in applications where the field mass is negligible or zero, including massless scalar perturbations and high-frequency analyses. It is also important in backgrounds that are not asymptotically flat. A cosmological constant, acceleration, a NUT parameter, or a conformal deformation changes the global geometry and can invalidate assumptions adopted in classifications tailored to asymptotically flat black holes (BH) \citep{KonoplyaRezzollaZhidenko2016,PapadopoulosKokkotas2021}.
An influential example of the latter, restricted type of classification is the work of Konoplya, Stuchl\'ik, and Zhidenko (KSZ) \citep{KonoplyaStuchlikZhidenko2018}. They determined a class of asymptotically flat axisymmetric black-hole metrics for which a massive KG equation and the HJ equation separate, using a specified metric parametrization, an event-horizon assumption, and a wave-function ansatz that permits a particular prefactor. Their resulting family includes Kerr, Kerr--Newman (KN), Kerr--Sen (KS), and related metrics. The result is highly useful in black-hole phenomenology, but its hypotheses do not provide a general test for a given circular stationary and axisymmetric (SAS) metric with non-flat asymptotics or without a horizon. Moreover, the final metric family is not a substitute for testing the separability of the determinant-dependent part of the KG operator in an arbitrary input coordinate system.

The purpose of this paper is to give such a test. We work with a circular SAS metric in coordinates adapted to the two Killing fields and with a diagonal metric on the two-dimensional $(r,\,\theta)$ orbit space. We seek conditions that are necessary and sufficient for complete multiplicative separation of the minimally coupled KG equation, first for a massless field and then for a massive field. The conditions are constructive: they can be checked using derivatives and factorization tests on the metric functions, without first fitting the metric to a Kerr-like parametrization. They do not require asymptotic flatness, a black-hole horizon, or the Einstein field equations. As applications, we show that the rotating Einstein--AdS--SU($N$) nonlinear sigma-model black hole (RASN-BH) \cite{FathiSekhmani2025}, although asymptotically non-flat, admits separation of both massless and massive KG equations. We further show that the rotating Lorentzian wormhole spacetime constructed in Ref.~\cite{KarJanaKar2025} also admits separation of both equations, despite being horizonless. Finally, we demonstrate that a radial conformal rescaling of the K(a)dS spacetime can satisfy the massless but not the massive criterion.

We use natural units $G=c=\hbar=1$ and metric signature $(-,+,+,+)$. The paper is organized as follows. Section~\ref{sec:sepcond} derives the separability criteria and their separated equations. Section~\ref{sec:applications} applies the criteria to an asymptotically non-flat black hole, a horizonless rotating wormhole, and a conformally rescaled KdS metric for which only the massless KG equation separates. Section \ref{sec:conclusion} summarizes the work and discusses interpretation and limitations. Appendix~\ref{app:ksz} compares the result with the KSZ metric family and shows that it is a subclass of our result. 

\section{SAS metric and KG equation}
\label{sec:criterion}

Consider a four-dimensional circular SAS spacetime with commuting Killing fields $\partial_t$ and $\partial_\phi$. It is known that the most general metric of such spacetime can be chosen as 
\begin{equation}
\dd s^2=g_{tt}\,\dd t^2+2g_{t\phi}\,\dd t\,\dd \phi+g_{\phi\phi}\,\dd\phi^2
+g_{rr}\,\dd r^2+g_{\theta\theta}\, \dd\theta^2
\label{eq:metric}
\end{equation}
where $(t,\,r,\,\theta,\,\phi)$ are the coordinates. 
All metric components are only functions of $(r,\theta)$ and independent of $t$ and $\phi$. We assume $g_{r\theta}=0$ and no mixed terms between $(t,\phi)$ and $(r,\theta)$, and we will refer to the $g_{ij}~(ij=tt,\,t\phi,\,\phi\phi)$ as the Killing sector of the metric. 

A minimally coupled scalar field of mass $\mu_s$ obeys
the KG equation of the form \begin{equation}
 \left(\Box_g-\mu_s^2\right)\Phi=0,
 \label{eq:KG}
\end{equation}
where the d'Alembertian is
\begin{equation}
 \Box_g\Phi=\frac{1}{\sqrt{-g}}\partial_\mu
 \left(\sqrt{-g}\,g^{\mu\nu}\partial_\nu\Phi\right).
 \label{eq:KGdal}
\end{equation}
and the metric determinant is $g=\det(g_{\mu\nu})$. 
Multiplication by $\sqrt{-g}$ and substituting the metric \eqref{eq:metric} yields
\begin{align}
 &\partial_r\left(\sqrt{-g}\,g^{rr}\partial_r\Phi\right)
 +\partial_\theta\left(\sqrt{-g}\,g^{\theta\theta}\partial_\theta\Phi\right) \notag\\
 &\quad+\sqrt{-g}\left(g^{tt}\partial_t^2+2g^{t\phi}\partial_t\partial_\phi
 +g^{\phi\phi}\partial_\phi^2-\mu_s^2\right)\Phi=0.
 \label{eq:KGexpanded}
\end{align}
The determinant is not an incidental factor in this expression: it controls the coefficients of the radial and angular first derivatives of the field, and hence can obstruct KG separability if this property is not satisfied.

Because of stationarity and axisymmetry, we can take the scalar field ansatz as
\begin{equation}
 \Phi(t,r,\theta,\phi)=e^{-i\omega t+im\phi}R(r)S(\theta),
 \label{eq:ansatz}
\end{equation}
where $\omega$ is the frequency and $m$ is the azimuthal integer number. Substituting Eqs. \eqref{eq:ansatz} into the KG equation \eqref{eq:KGexpanded} and dividing by $\Phi$ again yields the preliminary equation
\begin{align}
 &\frac{1}{R}\partial_r\left(\sqrt{-g}\,g^{rr}R'\right)
 +\frac{1}{S}\partial_\theta\left(\sqrt{-g}\,g^{\theta\theta}S'\right)\notag\\
 &\qquad+\sqrt{-g}\left(\mathcal{V}_{\omega m}-\mu_s^2\right)=0
 \label{eq:preliminary}
\end{align}
where $g^{\mu\nu}$ is the symmetric inverse metric and we have defined only for notational convenience the mode-dependent inverse-metric combination
\begin{equation}
 \mathcal{V}_{\omega m}(r,\theta)
 =-\omega^2g^{tt}+2\omega m g^{t\phi}-m^2g^{\phi\phi}.
 \label{eq:Vmode}
\end{equation}

Eq.~\eqref{eq:preliminary} is the starting point for the criterion of separability that will be discussed in detail in the next section. In general its terms depend on both $r$ and $\theta$, so the existence of the two Killing vectors alone does not imply separation.

\section{Separability Conditions}\label{sec:sepcond}

In this section, we present the necessary and sufficient conditions for the massless and massive KG equations in the SAS spacetimes. We will use the term \emph{complete multiplicative separability} to mean that Eq. \eqref{eq:preliminary} separates for arbitrary admissible values of $\omega$ and $m$ under the product ansatz~\eqref{eq:ansatz}, leaving one radial ODE and one angular ODE coupled only through a separation constant. The criterion below is local on a coordinate patch where the relevant functions are smooth and nonzero. The multiplier $\Lambda$ is allowed to be any smooth, nonvanishing function of $r$ and $\theta$.

\subsection{Massless KG equation}
\label{subsec:massless}

We first present the necessary and sufficient condition for the massless case, as follows.

\begin{theorem}[Massless KG equation separability]\label{thm:massless}\leavevmode

\noindent The massless minimally coupled KG equation with $\mu_s=0$ on the metric~\eqref{eq:metric} is completely multiplicatively separable in $(r,\theta)$ under the ansatz \eqref{eq:ansatz} if and only if there exists a smooth nonvanishing function $\Lambda(r,\theta)$ and single-variable functions $X(r)$, $Y(\theta)$, $F(r)$, $G(\theta)$, and $U_r^{ij}(r)$, $U_\theta^{ij}(\theta)$, for $ij\in\{tt,\,t\phi,\,\phi\phi\}$, such that
\begin{subequations}\label{eq:masslesscriterion}
\begin{align}
 \Lambda g^{rr}&=X(r), \label{eq:massless1}\\
 \Lambda g^{\theta\theta}&=Y(\theta), \label{eq:massless2}\\
 \Lambda g^{ij}&=U_r^{ij}(r)+U_\theta^{ij}(\theta),
 \quad ij\in\{tt,\,t\phi,\,\phi\phi\}, \label{eq:massless3}\\
 \frac{\sqrt{-g}}{\Lambda}&=F(r)G(\theta).
 \label{eq:massless4}
\end{align}
\end{subequations}
\end{theorem}

To show the sufficiency in Theorem \ref{thm:massless}, suppose the conditions ~\eqref{eq:massless1}-\eqref{eq:massless4} hold. Eqs.~\eqref{eq:massless1}, \eqref{eq:massless2}, and \eqref{eq:massless4} imply that
\begin{equation}\sqrt{-g}=\Lambda FG,\, \sqrt{-g}g^{rr}=FGX,\,\sqrt{-g}g^{\theta\theta}=FGY.
\end{equation}
Substituting these identities into Eq.~\eqref{eq:preliminary} and dividing by $FG$ gives the separated kinetic terms. The radial derivative term becomes
\begin{equation}
 \frac{1}{F(r)R(r)}\frac{\dd}{\dd r}\left(F(r)X(r)\frac{\dd R}{\dd r}\right),
 \label{eq:radialop}
\end{equation}
and the angular derivative term becomes
\begin{equation}
 \frac{1}{G(\theta)S(\theta)}\frac{\dd}{\dd\theta}
 \left(G(\theta)Y(\theta)\frac{dS}{\dd\theta}\right).
 \label{eq:angularop}
\end{equation}
Moreover, substituting Eq.~\eqref{eq:massless3} into the mode combination defined in Eq.~\eqref{eq:Vmode} gives
\begin{equation}
 \Lambda\mathcal{V}_{\omega m}
 =V_r(r;\omega,m)+V_\theta(\theta;\omega,m),
 \label{eq:Vsplit}
\end{equation}
where
\begin{subequations}
\label{eq:Vparts}    
\begin{align}
 V_r&=-\omega^2U_r^{tt}+2\omega m U_r^{t\phi}-m^2U_r^{\phi\phi}, \label{eq:Vrpart}\\
 V_\theta&=-\omega^2U_\theta^{tt}+2\omega m U_\theta^{t\phi}-m^2U_\theta^{\phi\phi}.
 \label{eq:Vthetapart}
\end{align}
\end{subequations}
Substitution of Eqs.~\eqref{eq:radialop}, \eqref{eq:angularop}, and \eqref{eq:Vsplit} into Eq.~\eqref{eq:preliminary} therefore gives a sum of a radial function and an angular function. Equating these terms to opposite constants yields 
\begin{subequations}
\label{eq:twomassless}
\begin{align}
 \frac{1}{F}\frac{\dd}{\dd r}\left(FX\frac{\dd R}{\dd r}\right)+V_r R&=\kappa R,
 \label{eq:radialmassless}\\
 \frac{1}{G}\frac{\dd}{\dd\theta}\left(GY\frac{dS}{\dd\theta}\right)+V_\theta S&=-\kappa S,
 \label{eq:angularmassless}
\end{align}    
\end{subequations}
where $\kappa$ is the separation constant.
This proves sufficiency.

To show the necessity in Theorem \ref{thm:massless}, 
conversely, we assume complete multiplicative separation in the chosen coordinates $(r,\,\theta)$ for arbitrary mode parameters $(\omega,\,m)$. The coefficients of $R''$ and $S''$ in Eq. \eqref{eq:preliminary} require a common nonzero multiplier $\Lambda(r,\theta)$ for which 
\begin{equation}
\Lambda(r,\theta) g^{rr}=X(r)~~\text{and}~~\Lambda(r,\theta) g^{\theta\theta}=Y(\theta), \label{eq:ltoxy}
\end{equation}
where $X(r)$ and $Y(\theta)$ are two arbitrary functions of their respective single variables, respectively. Otherwise no normalization will produce independent radial and angular second derivative terms. 

For the radial first-derivative terms of $R$ in Eq. \eqref{eq:preliminary}, after multiplying $\Lambda/\sqrt{-g}$ and using relation \eqref{eq:ltoxy}, they become
\begin{align}
& \Lambda\left[\partial_r g^{rr}+g^{rr}\partial_r\ln\sqrt{-g}\right]
\frac{R'}{R} \notag\\
&\qquad\qquad=\left[X'(r)+X(r)\partial_r\ln\left(\frac{\sqrt{-g}}{\Lambda}\right)\right] \frac{R'}{R}.
 \label{eq:necessityfirstderivative}
\end{align}
Clearly, since $X$ is radial, separation of these terms requires $\partial_r\ln(\sqrt{-g}/\Lambda)$ to depend on $r$ only. Similarly, the corresponding angular part in Eq. \eqref{eq:preliminary} requires $\partial_\theta\ln(\sqrt{-g}/\Lambda)$ to depend on $\theta$ only. Together these statements imply Eq.~\eqref{eq:massless4}.

Finally, because $\omega^2$, $\omega m$, and $m^2$ are independently variable coefficients, the weighted inverse-metric components $g^{ij}~(ij\in\{ tt,t\phi,\phi\phi\}$ multiplying them must each be sums of a radial and an angular function, which gives Eq.~\eqref{eq:massless3}.

The above conditions and arguments, when combined, are exactly Eqs. \eqref{eq:masslesscriterion} and therefore prove the necessity.

A few comments on the Theorem \ref{thm:massless} are in order. The first is that the Eq. \eqref{eq:masslesscriterion} are the conditions for complete product separation as in \eqref{eq:ansatz}. The necessity part of the theorem is confined to the specified Boyer--Lindquist type coordinates, product ansatz. It does not exclude separation after a nontrivial field prefactor in the ansatz, or the separability in other coordinate systems whose metric is not of the form \eqref{eq:metric}.
The second is a reminder that under the conditions of Theorem~\ref{thm:massless}, the two ODEs obtained after separation are the Eqs.\eqref{eq:twomassless}. They are equivalent to Eq.~\eqref{eq:preliminary} when $\mu_s=0$.

\subsection{Massive KG equation}
\label{subsec:massive}

The massive KG equation differs from the massless one only by the term $-\mu_s^2\sqrt{-g}$ in Eq.~\eqref{eq:preliminary}. If the conditions \eqref{eq:masslesscriterion} hold, this term, after multiplying $\Lambda/\sqrt{-g}$, should also be additively separable, along with the separation of the second and first derivative terms and the $\mathcal{V}_{\omega m}$ term. Therefore, we can formulate the following theorem regarding the separation of massive KG equation. 

\begin{theorem}[Massive KG equation separability]\label{thm:massive}\leavevmode

The massive minimally coupled KG equation with $\mu_s\neq 0$ is completely multiplicatively separable under the ansatz~\eqref{eq:ansatz} if and only if the conditions of Theorem~\ref{thm:massless} hold and, in addition,
\begin{equation}
 \Lambda(r,\theta)=\lambda_r(r)+\lambda_\theta(\theta)
 \label{eq:massiveextra}
\end{equation}
where $\lambda_r$ and $\lambda_\theta$ are two arbitrary single-variable functions, respectively. 
\end{theorem}

When Eq.~\eqref{eq:massiveextra} holds, substitution of Eqs.~\eqref{eq:masslesscriterion} and \eqref{eq:massiveextra} into the equation \eqref{eq:preliminary}, the resulting separated equations for massive KG equation are 
\begin{subequations}
    \label{eq:twomassive}
\begin{align}
 \frac{1}{F}\frac{\dd}{\dd r}\left(FX\frac{\dd R}{\dd r}\right)
 +\left(V_r-\mu_s^2\lambda_r\right)R&=\kappa R,
 \label{eq:radialmassive}\\
 \frac{1}{G}\frac{\dd}{\dd\theta}\left(GY\frac{dS}{\dd\theta}\right)
 +\left(V_\theta-\mu_s^2\lambda_\theta\right)S&=-\kappa S.
 \label{eq:angularmassive}
\end{align}    
\end{subequations}

Several comments on Theorems \ref{thm:massless} and \ref{thm:massive} are in order here. First is that, comparing Theorem \ref{thm:massive} with Theorem \ref{thm:massless}, it is clear that the necessary and sufficient condition for the separability of massive field is strictly stronger than the massless one. Secondly, Theorem \ref{thm:massive} is actually equivalent to the conditions found by Carter \cite{Carter1968CMP} in Eqs. (43), (45), (47) and (70). In that work, the separability of both the HJ and KG equations are discussed and a particular structure of the metric allowing separation is given. Thirdly, Theorems \ref{thm:massless} and \ref{thm:massive}, after removing the condition \eqref{eq:massless4}, are also respectively the necessary and sufficient conditions for the separability of massless and massive HJ equations, i.e., 
\begin{equation}
    g^{\mu\nu}\partial_\mu \mathcal{S} \partial_\nu \mathcal{S}+\mu_s^2 =0
\end{equation}
with $\mu_s$ zero or nonzero, and where for the SAS spacetime the Jacobi action takes the form 
\begin{align}
   \mathcal{S}=-Et+L_z\phi +\mathcal{S}_r(r)+\mathcal{S}_\theta(\theta).
\end{align}
Last but not the least, we remind that conditions in these theorems are also independent of whether the spacetime is asymptotically flat. For asymptotically non-flat spacetimes, these criteria still can be used to judge whether a metric allows the separation of the KG equation. 

\section{Test of separability, construction of the separated equations, and the parameterization of the metric}
\label{subsec:procedure}

In this section, we will develop a practical procedure to test whether a given metric satisfies Theorem \ref{thm:massless} or Theorem \ref{thm:massive}. Furthermore, for metrics that allow the separation, this procedure gives a direct construction of every coefficient appearing in Eqs.~\eqref{eq:twomassless}, or in Eqs.~\eqref{eq:twomassive} and \eqref{eq:angularmassive}, and therefore a construction of the separated equations. The construction below is local on a regular patch on which the relevant functions do not vanish. We then summarize the standard parameterization of the metric tensor allowing the separation of the massless and massive KG equations. 

\subsection{Test of separabilities}

\subsubsection{Test of the separability conditions}
\label{subsec:testofsepcond}

If the metric allows the existence of a $\Lambda(r,\theta)$ satisfying conditions \eqref{eq:massless1} and \eqref{eq:massless2}, 
then the ratio of the two inverse meridional components 
\begin{align}
 H(r,\theta)\equiv\frac{g^{rr}}{g^{\theta\theta}}
 \label{eq:hdef}
 \end{align}
will clearly satisfy 
\begin{align}
H(r,\theta)= \frac{X(r)}{Y(\theta)} \label{eq:hsub}
\end{align}
and therefore we have the first test condition:
\begin{align}
     \partial_r\partial_\theta\ln|H|=0.
 \label{eq:ratiodifferential}
\end{align}
This derivation can also be made conversely: once the ratio function satisfies Eq. \eqref{eq:ratiodifferential}, then it must be of the form \eqref{eq:hsub} and consequentially the definition \eqref{eq:hdef} implies the existence of a multiplier 
\begin{align}
    \Lambda(r,\theta)=\frac{X(r)}{g^{rr}(r,\theta)}=\frac{Y(\theta)}{g^{\theta\theta}(r,\theta)}.
    \label{eq:lambdainothers}
\end{align}
In other words, if the test in Eq.~\eqref{eq:ratiodifferential} fails, no common multiplier can satisfy both Eqs. \eqref{eq:massless1} or \eqref{eq:massless2} and then strict product separation fails in this coordinate chart for both massless and massive fields.

Once the condition \eqref{eq:ratiodifferential} is satisfied, then the functions $X(r)$ and $Y(\theta)$ can be chosen as 
\begin{subequations}
 \label{eq:XYconstruct}
 \begin{align}
&X(r)=H(r,\theta_*)=\frac{g^{rr}(r,\theta_*)}{g^{\theta\theta}(r,\theta_*)}, \label{eq:Xconstruct}
\\
&Y(\theta)=\frac{H(r_*,\theta_*)}{H(r_*,\theta)}=\frac{g^{rr}(r_*,\theta_*)}{g^{\theta\theta}(r_*,\theta_*)}\frac{g^{\theta\theta}(r_*,\theta)}{g^{rr}(r_*,\theta)}.
 \label{eq:Yconstruct}
\end{align}
\end{subequations}
where an irrelevant normalization factor can be distributed among $X$ and $Y$ and $(r_*,\theta_*)$ is an arbitrary reference point in the coordinate patch. Then Eq. \eqref{eq:lambdainothers} determines the multiplier $\Lambda(r,\theta)$ from the metric, rather than requiring it to be guessed:
\begin{align}
 \Lambda(r,\theta)&=\frac{g^{rr}(r,\theta_*)}{g^{\theta\theta}(r,\theta_*)g^{rr}(r,\theta)}  \label{eq:constructLambda}\\
 &=\frac{g^{rr}(r_*,\theta_*)}{g^{\theta\theta}(r_*,\theta_*)}\frac{g^{\theta\theta}(r_*,\theta)}{g^{rr}(r_*,\theta)g^{\theta\theta}(r,\theta)}.\label{eq:constructlambda2}
\end{align}
Note the two expressions above are actually equivalent and both are usable to express $\Lambda(r,\theta)$. 

With $\Lambda$ fixed by Eq.~\eqref{eq:constructLambda}  or \eqref{eq:constructlambda2}, we can define
for each independent Killing-sector component $ij=tt,\,t\phi,\,\phi\phi$ a function $K^{ij}$ as
\begin{equation}
 K^{ij}(r,\theta)\equiv\Lambda(r,\theta)g^{ij}(r,\theta).
 \label{eq:KABconstruct}
\end{equation}
The additive-separability condition in Eq.~\eqref{eq:massless3} is then equivalent to the following second test condition
\begin{equation}
 \partial_r\partial_\theta K^{ij}=0
 \quad (ij=tt,\,t\phi,\,\phi\phi).
 \label{eq:addtest}
\end{equation}

With $\Lambda$ fixed by Eq.~\eqref{eq:constructLambda}  or \eqref{eq:constructlambda2}, we can also define another ratio function 
\begin{equation}
 Q(r,\theta)\equiv\frac{\sqrt{-g}}{\Lambda}.
 \label{eq:Qconstruct}
\end{equation}
The determinant condition in Eq.~\eqref{eq:massless4} then transforms to the third test condition of the form
\begin{equation}
 \partial_r\partial_\theta\ln|Q|=0.
 \label{eq:dettest}
\end{equation}
Conversely, if Eq. \eqref{eq:dettest} does not hold, then as argued near Eq. \eqref{eq:necessityfirstderivative}, the first derivative term will not allow the KG equation \eqref{eq:preliminary} to separate completely. 

Finally, for the separation of massive field equation, the additional condition \eqref{eq:massiveextra} can also be applied to the $\Lambda$ given by \eqref{eq:constructLambda} or \eqref{eq:constructlambda2}, and this condition is then transformed to the extra test
\begin{equation}
 \partial_r\partial_\theta\Lambda=0.
 \label{eq:massivetest}
\end{equation}
Conversely, if this test is not satisfied, then $\Lambda$ would not be splittable into sum of radial and angular parts and the condition \eqref{eq:massiveextra} will not be uniformly satisfied. 

The tests \eqref{eq:ratiodifferential}, \eqref{eq:addtest}, \eqref{eq:dettest} for the massless KG equation, and these tests together with the test \eqref{eq:massivetest} for the massive case, constitute one of the central results of the current paper. They provide us a simple procedure, once the metric functions are known, to judge whether one given SAS spacetime allows or not the separation of massless and massive scalar field minimally coupled to gravity. 
If the metric functions can pass the former three tests, then the massless KG equation is multiplicatively separable. If in addition, the last test is also fulfilled, then the massive KG equation is also separable. 
If the metric functions are not smooth in the entire spacetime, e.g. the spacetime is split into different smooth patches, or in the definition of relevant functions there exists singular points, then these tests have to be examined separately on each patch to ensure the separabilities throughout the spacetime. 

\subsection{Construction of the separated equations}
\label{eq:constructsepeq}

In this subsection, we assume that the metric functions satisfy the theorems proposed in Sec. \ref{sec:sepcond} or test conditions in Subsec. \ref{subsec:testofsepcond}, and then try to find the forms of $X,\,Y,\,F,\,G,\, U^{ij}_r,\,U^{ij}_\theta$ and/or $\lambda_r,\,\lambda_\theta$ and then the separated KG equations. 

In Subsec. \ref{subsec:testofsepcond}, we have constructed the functions $X,\,Y$ and $\Lambda$ when the metric functions pass the first test condition \eqref{eq:ratiodifferential}.

Further, if the metric satisfies the second test \eqref{eq:addtest}, one explicit decomposition of $K^{ij}$, fixing the additive constant by requiring $U_r^{ij}(r_*)=0$, is
\begin{subequations}\label{eq:Uconstruct}
\begin{align}
 U_r^{ij}(r)&=K^{ij}(r,\theta_*)-K^{ij}(r_*,\theta_*),\label{eq:Urconstruct}\\
 U_\theta^{ij}(\theta)&=K^{ij}(r_*,\theta).\label{eq:Uthetaconstruct}
\end{align}
\end{subequations}
Substituting of Eqs.~\eqref{eq:Uconstruct} into the two potentials in Eq.~\eqref{eq:Vsplit} yields
\begin{subequations}
\label{eq:Vconstruct}
\begin{align}
 V_r(r;\omega,m)=&\Lambda(r,\theta_*)\left[-\omega^2g^{tt}(r,\theta_*)+2\omega m g^{t\phi}(r,\theta_*)\right.\notag\\
 &\left.-m^2g^{\phi\phi}(r,\theta_*)\right]-\Lambda(r_*,\theta_*)\left[-\omega^2g^{tt}(r_*,\theta_*)\right.\notag\\
 &\left.+2\omega m g^{t\phi}(r_*,\theta_*)-m^2g^{\phi\phi}(r_*,\theta_*)\right],\label{eq:Vrconstruct}\\
 V_\theta(\theta;\omega,m)=&\Lambda(r_*,\theta)\left[-\omega^2g^{tt}(r_*,\theta)+2\omega mg^{t\phi}(r_*,\theta)\right.\notag\\
 &\left.-m^2g^{\phi\phi}(r_*,\theta)\right].\label{eq:Vthetaconstruct}
\end{align}
\end{subequations}

If the third test \eqref{eq:dettest} also holds, the required factors $F(r)$ and $G(\theta)$ in Eq. \eqref{eq:massless4} can be obtained by evaluating $Q$ along the two coordinate lines through the reference point
\begin{subequations}
\label{eq:FGconstruct}
    \begin{align}
& F(r)=Q(r,\theta_*)=\frac{\sqrt{-g(r,\theta_*)}}{\Lambda(r,\theta_*)}, \label{eq:Fconstruct}\\
& G(\theta)=\frac{Q(r_*,\theta)}{Q(r_*,\theta_*)}=\frac{\sqrt{-g(r_*,\theta)}}{\Lambda(r_*,\theta)}\frac{\Lambda(r_*,\theta_*)}{\sqrt{-g(r_*,\theta_*)}}.
 \label{eq:Gconstruct}
\end{align}
\end{subequations}
This way, $Q=FG$ by construction, with the overall constant allocated between $F$ and $G$ fixed by the reference-point convention. Again, in Eqs. \eqref{eq:FGconstruct} the expression for $\Lambda$ can use either Eqs. \eqref{eq:constructLambda} or \eqref{eq:constructlambda2}.

Lastly, once the last test \eqref{eq:massiveextra} is fulfilled, then one convenient split of $\Lambda$ into $\lambda_r$ and $\lambda_\theta$ is
\begin{equation}
 \lambda_r(r)=\Lambda(r,\theta_*)-\Lambda(r_*,\theta_*),\qquad
 \lambda_\theta(\theta)=\Lambda(r_*,\theta)
 \label{eq:lambdasplitconstruct}
\end{equation}
where $\Lambda$ is still given by either Eq. \eqref{eq:constructLambda} or \eqref{eq:constructlambda2}.
The additive decompositions here, as well as in Eqs.~\eqref{eq:Uconstruct} are not unique. An arbitrary constant can be transferred from the radial part to the angular part, with the corresponding change in the numerical value assigned to the separation constant $\kappa$. This freedom does not affect whether separation occurs.

In Eqs. \eqref{eq:XYconstruct}, \eqref{eq:FGconstruct}, \eqref{eq:Vconstruct} and \eqref{eq:lambdasplitconstruct}, the functions $X(r),\,Y(\theta),\,F(r),\,G(\theta),\, V_r(r),\,V_\theta(\theta),\,\lambda_r(r),\,\lambda_\theta(\theta)$ can all be well constructed from the metric functions once they are known. Therefore, the corresponding separated equations can be directly obtained by substituting these single variable functions into Eqs. \eqref{eq:twomassless} for the massless KG equation, and Eqs. \eqref{eq:twomassive} for the massive KG equation. We will not repeat them here. 

\subsection{Parametrized form of the metric}
\label{eq:parametric}

If a SAS metric of the form \eqref{eq:metric}  satisfies the Theorem \ref{thm:massless}, then from the conditions \eqref{eq:massless1}, \eqref{eq:massless2}, \eqref{eq:massless3}, the contravariant metric must take the following matrix form (in the order of $(t,\,r,\,\theta,\,\phi)$)
\begin{align}
g^{ab}=\frac{1}{\Lambda}
\begin{pmatrix}
U_r^{tt}+U_\theta^{tt} & 0 & 0
& U_r^{t\phi}+U_\theta^{t\phi}\\
0 & X & 0 & 0\\
0 & 0 & Y & 0\\
U_r^{t\phi}+U_\theta^{t\phi} & 0 & 0
& U_r^{\phi\phi}+U_\theta^{\phi\phi}
\end{pmatrix}
\label{eq:contrametric}
\end{align}
where $X,\,U_r^{ij}$ and $Y,\,U_\theta^{ij}$ are arbitrary functions of $r$ and $\theta$ respectively. In addition, the $\Lambda$ should further satisfy the condition \eqref{eq:massless4}, which after solving the covariant metric $g_{\mu\nu}$ from Eq. \eqref{eq:contrametric} and its determinant $g$, becomes
\begin{align}
     \Lambda^2 =-X(r)Y(\theta)D(r,\theta) F^2(r)G^2(\theta).
\label{eq:lambdainxydfg}
\end{align}
where the Killing-sector determinant function is 
\begin{align} 
D(r,\theta)=& \bigl[U_r^{\phi\phi}(r)+U_\theta^{\phi\phi}(\theta)\bigr] \bigl[U_r^{tt}(r)+U_\theta^{tt}(\theta)\bigr]\notag\\ 
&-\bigl[U_r^{t\phi}(r)+U_\theta^{t\phi}(\theta)\bigr]^2<0. 
\label{eq:dinu}
\end{align}
Now since $F(r)$ and $G(\theta)$ in $\Lambda$ are arbitrary, we can let them absorb the $X(r)$ and $Y(\theta)$ respectively according to
\begin{align}
     \widehat F(r)=\sqrt{X(r)}F(r),\qquad \widehat G(\theta)=\sqrt{Y(\theta)}G(\theta),
\end{align}
so that Eq. \eqref{eq:lambdainxydfg} becomes 
\begin{align}
    \Lambda(r,\theta) =\widehat F(r)\widehat G(\theta)\sqrt{-D(r,\theta)}
    \label{eq:lambdainfgd}
\end{align}
where $\widehat F(r),\, \widehat G(\theta)$ are also arbitrary functions. Conversely, if $\Lambda$ can be expressed in the above form, then it is also clear that the determinant condition \eqref{eq:massless4} will always be satisfied.

Combining Eqs. \eqref{eq:contrametric} and \eqref{eq:lambdainfgd}, we then obtain the necessary and sufficient form of the contravariant metric, for the massless KG equation to be separable in this metric, as the multiplicative form in Eq. \eqref{eq:ansatz}, i.e.,
\begin{align}
g^{ab}
=&\frac{1}{\widehat F(r)\widehat G(\theta)
\sqrt{-D(r,\theta)}}\notag\\
&\times
\begin{pmatrix}
U_r^{tt}+U_\theta^{tt} & 0 & 0
& U_r^{t\phi}+U_\theta^{t\phi}\\
0 & X & 0 & 0\\
0 & 0 & Y & 0\\
U_r^{t\phi}+U_\theta^{t\phi} & 0 & 0
& U_r^{\phi\phi}+U_\theta^{\phi\phi}
\end{pmatrix}
\label{eq:contrametric2}
\end{align}
where $D(r,\theta)$ is given in Eq. \eqref{eq:dinu}. 
In this parameterization of the metric, the intermediate multiplier $\Lambda$ is completely eliminated. It suggests that the separability of the massless equation in the SAS spacetime, is characterized by ten arbitrary single-variable functions $\{X(r),\,U_r^{ij}(r),\,\widehat F(r);\,Y(\theta),\,U_\theta^{ij}(\theta),\,\widehat G(\theta)\}~(ij\in tt,t\phi,\phi\phi)$ and a specific form \eqref{eq:contrametric2} of the metric. 

For Theorem \ref{thm:massive}, we know that for the separability of massive KG equation, we only need to impose one more condition on Eq. \eqref{eq:contrametric2} in order to yield the necessary and sufficient form of the contravariant metric, i.e., functions in this tensor must satisfy
\begin{align}
    \widehat F(r)\widehat G(\theta)\sqrt{-D(r,\theta)}=\lambda_r(r)+\lambda_\theta(\theta) \label{eq:massiveextra2}
\end{align}
for some arbitrary functions $\lambda_r$ and $\lambda_\theta$. Unfortunately, this equation cannot be simplified to shorter form without losing any generality. Therefore we will keep it this form.

Eq. \eqref{eq:contrametric2}, and this equation together with condition \eqref{eq:massiveextra2} are the most general parameterization of the metric that allows the separation of the massless and massive KG equation respectively. However, if  our target is to find the most concise form of the metric, we can eliminate two functions $\widehat F,\,\widehat G$ in the metric \eqref{eq:contrametric2}  by a coordinate transformation. Consider the transform from $r,\,\theta$ to $\bar r,\,\bar\theta$ such that
\begin{align}
    \dd \bar r=\sqrt{\frac{\widehat F(r)}{X(r)}}\dd r,\quad      \dd \bar \theta=\sqrt{\frac{\widehat G(\theta)}{Y(\theta)}}\dd \theta,
\end{align}
and define the new functions 
\begin{align}
    \bar{X}(\bar r)=\widehat F(r(\bar r)),\quad
        \bar{Y}(\bar \theta)=\widehat G(\theta(\bar \theta)),
\end{align}
then the contravariant metric becomes, after dropping the bars of $(\bar r,\,\bar\theta)$,
\begin{align}
g^{ab}
=&\frac{1}{\bar X(r)\bar Y(\theta)
\sqrt{-D(r,\theta)}}\notag\\
&\times
\begin{pmatrix}
U_r^{tt}+U_\theta^{tt} & 0 & 0
& U_r^{t\phi}+U_\theta^{t\phi}\\
0 & \bar X(r) & 0 & 0\\
0 & 0 & \bar Y(\theta) & 0\\
U_r^{t\phi}+U_\theta^{t\phi} & 0 & 0
& U_r^{\phi\phi}+U_\theta^{\phi\phi}
\end{pmatrix}
\label{eq:contrametric3}
\end{align}
where $D$ is formally still given by Eq. \eqref{eq:dinu}. The form of Eq. \eqref{eq:contrametric3} implies that under coordinate transformations, the number of free arbitrary functions of separable metric can be slightly reduced.

\section{Applications}
\label{sec:applications}

In this section, we apply the theorems \ref{thm:massless} and \ref{thm:massive} and the procedure outlined in Subsec.~\ref{subsec:procedure} to several SAS spacetimes to illustrate how they work. In particular, we study examples that are asymptotically non-flat, horizonless, or allow the separation of only the massless but not the massive KG equation. To our knowledge, the separability properties of the KG equation demonstrated below have not been reported previously. The applications to more familiar spacetimes, including Kerr, KN and KS spacetimes, are given in Appendix~\ref{subsec:flatfamily}.

\subsection{An asymptotically non-flat spacetime: Rotating Einstein--AdS--SU($N$) nonlinear sigma model black hole}
\label{subsec:RASN}

A primary advantage of our criteria is that it does not invoke asymptotic flatness. In this subsection, we consider the rotating Einstein--AdS--SU($N$) nonlinear sigma model black hole (RASN-BH) constructed in
Ref.~\cite{FathiSekhmani2025}. This spacetime is asymptotically non-flat and therefore the separability of the KG equation can not be analyzed using KSZ metric structure. 

In Boyer--Lindquist coordinates,
the line element of the RASN-BH spacetime is
\begin{align}
\dd s^2=&
\frac{\rho^2}{\Delta_r}\,\dd r^2
+\frac{\rho^2}{\Delta_\theta}\,\dd \theta^2-\frac{\Delta_r}{\Sigma^2\rho^2}
  \left(\dd t-a\sin^2\theta\,\dd  \phi\right)^2\nonumber\\
&+\frac{\Delta_\theta\sin^2\theta}{\Sigma^2\rho^2}
  \left(a\,\dd t-(r^2+a^2)\dd \phi\right)^2,
\label{eq:RASN_metric}
\end{align}
where
\begin{subequations}
\begin{align}
\Delta_r=&(r^2+a^2)
\left(1-\frac{\Lambda_\mathrm{c}}{3}r^2\right)-2Mr
-\frac{\kappa_\sigma K N(N^2-1)}{6}r^2,
\label{eq:RASN_Delta_r}\\
\rho^2=&r^2+a^2\cos^2\theta,
\label{eq:RASN_rho}\\
\Delta_\theta=&1+\frac{\Lambda_\mathrm{c} a^2}{3}\cos^2\theta,
\label{eq:RASN_Delta_theta}\\
\Sigma=&1+\frac{\Lambda_\mathrm{c} a^2}{3}.
\label{eq:RASN_Sigma}
\end{align}    
\end{subequations}
Here, $M$ and $a$ are the mass and spin of the spacetime, $\Lambda_\mathrm{c}<0$ is the cosmological constant, and $\kappa_\sigma$, $K$ and $N$ characterize the nonlinear sigma model. Their values determine the deviation of the spacetime from the K(a)dS BH. 

From the metric \eqref{eq:RASN_metric}, we can immediately work out meridional components of the inverse metric and their ratio \eqref{eq:hdef} as
\begin{equation}
g^{rr}=\frac{\Delta_r}{\rho^2},
\quad
g^{\theta\theta}=\frac{\Delta_\theta}{\rho^2},\qquad H(r,\theta)=\frac{g^{rr}}{g^{\theta\theta}}=\frac{\Delta_r(r)}{\Delta_\theta(\theta)}.
\end{equation}
Consequently, the first test condition \eqref{eq:ratiodifferential} is satisfied: 
\begin{equation}
\partial_r\partial_\theta
\ln\left|H\right|=\partial_r\partial_\theta
\ln\left|\frac{\Delta_r(r)}{\Delta_\theta(\theta)}
\right|=0.
\label{eq:RASN-ratio}
\end{equation}

Choosing the reference point in Eqs. \eqref{eq:XYconstruct} and \eqref{eq:constructLambda} to be at $\theta_*=\pi/2$, then from these equation we immediately have
\begin{align}
&X(r)=\Delta_r(r),
\qquad
Y(\theta)=\Delta_\theta(\theta).
\label{eq:RASN-XY}\\
&\Lambda(r,\theta)
=\frac{X(r)}{g^{rr}}
=\frac{Y(\theta)}{g^{\theta\theta}}
=\rho^2.
\label{eq:RASN-Lambda}
\end{align}

The determinant of the metric is
\begin{equation}
\sqrt{-g}=\frac{\rho^2\sin\theta}{\Sigma^2}.
\label{eq:RASN-determinant}
\end{equation}
Using Eq.~\eqref{eq:RASN-Lambda}, we find the ratio function in Eq. \eqref{eq:Qconstruct} to be
\begin{equation}
Q(r,\theta)=\frac{\sqrt{-g}}{\Lambda}
=\frac{\sin\theta}{\Sigma^2},
\qquad
\partial_r\partial_\theta
\ln\left|Q\right|=0.
\label{eq:RASN-determinant-test}
\end{equation}
The determinant test \eqref{eq:dettest} is therefore satisfied. Moreover, the functions $F$ and $G$ in Eq. \eqref{eq:FGconstruct} are 
\begin{equation}
F(r)=\frac{1}{\Sigma^2},
\qquad
G(\theta)=\sin\theta.
\label{eq:RASN-FG}
\end{equation}

The nonzero inverse-metric components in the Killing sector are found to be
\begin{subequations}
    \begin{align}
g^{tt}
&=-\frac{\Sigma^2}{\rho^2}
\left[
\frac{(r^2+a^2)^2}{\Delta_r}
-\frac{a^2\sin^2\theta}{\Delta_\theta}
\right],
\label{eq:RASN-gtt}\\
g^{t\phi}
&=-\frac{a\Sigma^2}{\rho^2}
\left[
\frac{r^2+a^2}{\Delta_r}
-\frac{1}{\Delta_\theta}
\right],
\label{eq:RASN-gtphi}\\
g^{\phi\phi}
&=\frac{\Sigma^2}{\rho^2}
\left[
\frac{1}{\Delta_\theta\sin^2\theta}
-\frac{a^2}{\Delta_r}
\right].
\label{eq:RASN-gphiphi}
\end{align}
\end{subequations}
Multiplying these expressions by 
$\Lambda$ in Eq. \eqref{eq:RASN-Lambda}, one can construct the $K^{ij}$ in Eq. \eqref{eq:KABconstruct} as
\begin{equation}
K^{ij}
=U_r^{ij}(r)+U_\theta^{ij}(\theta),
\quad ij=tt,\,t\phi,\,\phi\phi,
\label{eq:RASN-U-decomposition}
\end{equation}
where
\begin{subequations}
    \begin{align}
U_r^{tt}
&=-\frac{\Sigma^2(r^2+a^2)^2}{\Delta_r},
&
U_\theta^{tt}
&=\frac{\Sigma^2a^2\sin^2\theta}{\Delta_\theta},
\label{eq:RASN-Utt}\\
U_r^{t\phi}
&=-\frac{\Sigma^2a(r^2+a^2)}{\Delta_r},
&
U_\theta^{t\phi}
&=\frac{\Sigma^2a}{\Delta_\theta},
\label{eq:RASN-Utphi}\\
U_r^{\phi\phi}
&=-\frac{\Sigma^2a^2}{\Delta_r},
&
U_\theta^{\phi\phi}
&=\frac{\Sigma^2}{\Delta_\theta\sin^2\theta}.
\label{eq:RASN-Uphiphi}
\end{align}
\end{subequations}
Thus, all three Killing-sector tests specified in Eq. \eqref{eq:addtest} are satisfied, i.e.,
\begin{equation}
\partial_r\partial_\theta
K^{ij}=0,
\qquad ij=tt,t\phi,\phi\phi.
\label{eq:RASN-Killing-test}
\end{equation}
The corresponding radial and angular potentials $V_r$ and $V_\theta$ in Eq. \eqref{eq:Vconstruct} are
\begin{subequations}
\label{eq:RASN-Vs}
    \begin{align}
V_r(r;\omega,m)
&=-\omega^2U_r^{tt}
+2\omega m U_r^{t\phi}
-m^2U_r^{\phi\phi}
\nonumber\\
&=\frac{\Sigma^2
\left[\omega(r^2+a^2)-am\right]^2}{\Delta_r},
\label{eq:RASN-Vr}\\[1ex]
V_\theta(\theta;\omega,m)
&=-\omega^2U_\theta^{tt}
+2\omega m U_\theta^{t\phi}
-m^2U_\theta^{\phi\phi}
\nonumber\\
&=-\frac{\Sigma^2
\left(m-a\omega\sin^2\theta\right)^2}
{\Delta_\theta\sin^2\theta}.
\label{eq:RASN-Vtheta}
\end{align}
\end{subequations}

We have now constructed all functions required by the
massless separability theorem, i.e., the functions $X,\,Y$ in Eq. \eqref{eq:RASN-XY}, $F,\,G$ in Eq. \eqref{eq:RASN-FG} and $V_r,\,V_\theta$ in Eq. \eqref{eq:RASN-Vs}. Substituting them into Eqs.~\eqref{eq:twomassless}, we obtain the separated equations for the massless KG equation
\begin{subequations}
\begin{align}
&\frac{\dd }{\dd r}
\left(\Delta_r\frac{\dd R}{\dd r}\right)
+\frac{\Sigma^2[\omega(r^2+a^2)-am]^2}{\Delta_r}R
=\kappa R,
\label{eq:RASN-radial-massless}\\
&\frac{1}{\sin\theta}
\frac{\dd }{\dd \theta}
\left(\Delta_\theta\sin\theta
\frac{\dd S}{\dd \theta}\right)
-\frac{\Sigma^2(m-a\omega\sin^2\theta)^2}
{\Delta_\theta\sin^2\theta}S
=-\kappa S.
\label{eq:RASN-angular-massless}
\end{align}
\end{subequations}
Here, $\kappa$ is the separation constant of our theorem.

If the field is massive, then we should further check the extra additive test \eqref{eq:massiveextra} on $\Lambda(r,\theta)$, which is clearly satisfied by its form
\begin{equation}
\Lambda(r,\theta)=\rho^2
=r^2+a^2\cos^2\theta.
\label{eq:RASN-Lambda-additive}
\end{equation}
Splitting this and choosing the reference coordinate $r_*=r_+$ where $r_+$ is larger than the largest root of $\Delta_r(r)=0$ so that we are on the coordinate patch outside the BH, the two functions in Eq. \eqref{eq:lambdasplitconstruct} are found to be
\begin{equation}
\lambda_r(r)=r^2-r_+^2,
\qquad
\lambda_\theta(\theta)=r_+^2+a^2\cos^2\theta.
\label{eq:RASN-lambda-components}
\end{equation}
Substituting these functions into Eqs. \eqref{eq:twomassive}, one obtains the massive radial and angular equations
\begin{subequations}
    \begin{align}
&\frac{\dd }{\dd r}
\left(\Delta_r\frac{\dd R}{\dd r}\right)
+\left[
\frac{\Sigma^2[\omega(r^2+a^2)-am]^2}{\Delta_r}
-\mu_s^2r^2
\right]R
=\kappa R,
\label{eq:RASN-radial-massive}\\
&\frac{1}{\sin\theta}
\frac{\dd }{\dd \theta}
\left(\Delta_\theta\sin\theta
\frac{\dd S}{\dd \theta}\right)
-\left[
\frac{\Sigma^2(m-a\omega\sin^2\theta)^2}
{\Delta_\theta\sin^2\theta}\right.\notag\\
&\qquad\qquad\qquad\qquad\qquad
+\mu_s^2a^2\cos^2\theta
\bigg]S
=-\kappa S.
\label{eq:RASN-angular-massive}
\end{align}
\end{subequations}

This example demonstrates that the proposed conditions not only shows the separability of both the massless and massive KG equations, but also explicitly constructs the multiplier $\Lambda$, the radial and angular factors $X,\,Y,\,F,\,G$, and the potentials $V_r,\,V_\theta$ that appear in the separated equations. The result follows directly from the metric functions and does not require first assuming a pre-existing separated form of the KG equation. In particular, the exemplary metric \eqref{eq:RASN_metric} lies outside the applicable assumptions of the KSZ metric structure specified in Eq. \eqref{eq:KSZgeneral} and \eqref{eq:KSZfamily}.

\subsection{A horizonless rotating spacetime: rotating Lorentzian wormhole}
\label{subsec:rotatingwormhole}

We next consider a rotating Lorentzian wormhole spacetime constructed by Kar, Jana, and Kar in Ref.~\cite{KarJanaKar2025}. This geometry is particularly interesting for our purpose because it is asymptotically flat but does not possess an event horizon. Moreover, its metric functions have genuine dependence on both $r$ and $\theta$. The authors have explicitly demonstrated the separability of the null HJ equation and identified the corresponding Carter constant when studying the wormhole shadow. However, they left the separability of the KG equation for future work. We therefore apply our criteria to this spacetime to investigate the separability of both massless and massive KG equations.

In Boyer--Lindquist coordinates, the line element of the rotating wormhole spacetime is
\begin{align}
\dd s^2=&
-\left(1-\frac{2\mathfrak{m}(r)r}{\rho^2}\right)
\dd t^2
-\frac{4\mathfrak{m}(r)ra\sin^2\theta}{\rho^2}
\dd t\,\dd \phi
\nonumber\\
&+\frac{\rho^2}{\Delta_r}\dd r^2
+\rho^2\dd \theta^2
\nonumber\\
&+\sin^2\theta
\left[
r^2+a^2+
\frac{2\mathfrak{m}(r)ra^2\sin^2\theta}{\rho^2}
\right]\dd \phi^2,
\label{eq:wormhole_metric}
\end{align}
where
\begin{subequations}
\label{eq:wormhole_functions}
\begin{align}
\rho^2=&r^2+a^2\cos^2\theta,
\label{eq:wormhole_Sigma}\\
\mathfrak{m}(r)=&
\frac{r}{2}\left[
1-\frac{\left(p+\sqrt{1-2M/r}\right)^2}{(p+1)^2}
\right],
\label{eq:wormhole_massfunction}\\
\Delta_r=&
\left(1-\frac{2M}{r}\right)
\left[
r^2+
\frac{a^2(p+1)^2}
{\left(p+\sqrt{1-2M/r}\right)^2}
\right].
\label{eq:wormhole_Deltar}
\end{align}
\end{subequations}
Here $M$ and $a$ are the mass and spin parameters, respectively, and $p$ is an additional dimensionless parameter characterizing the deviation from the Kerr spacetime. The wormhole corresponds to $p>0$, whereas the limit $p=0$ recovers the Kerr spacetime. Its radial coordinate covers $r\geq 2M$, with the throat located at $r_0=2M$. The lapse function remains positive throughout the wormhole geometry, so there is no event horizon. The following calculations are performed on a regular coordinate patch with $r>2M$.

From the metric \eqref{eq:wormhole_metric}, the meridional components of the inverse metric and the determinant are found to be
\begin{equation}
g^{rr}=\frac{\Delta_r}{\rho^2},
\quad
g^{\theta\theta}=\frac{1}{\rho^2},
\quad
\sqrt{-g}
=\rho^2\sin\theta
\sqrt{\frac{\Delta_\phi}{\Delta_r}},
\label{eq:wormhole_components}
\end{equation}
where 
\begin{align}
\Delta_\phi(r)\equiv& r^2-2\mathfrak{m}(r)r+a^2\nonumber\\
=&\frac{r^2\left(p+\sqrt{1-2M/r}\right)^2}{(p+1)^2}
+a^2.
\label{eq:wormhole_Deltaphi}
\end{align}
Notice that $\Delta_\phi$ and $\Delta_r$ are generally different. In particular, $\Delta_\phi>0$ for $p>0$ and $r\geq 2M$, whereas $\Delta_r$ vanishes at the throat. 
Consequently, the ratio function defined in Eq.~\eqref{eq:hdef} is
\begin{equation}
H(r,\theta)=\frac{g^{rr}}{g^{\theta\theta}}
=\Delta_r(r),
\label{eq:wormhole_ratio}
\end{equation}
which immediately satisfies the first test condition
\begin{equation}
\partial_r\partial_\theta\ln|H|=0.
\label{eq:wormhole_ratio_test}
\end{equation}

Choosing the reference point coordinate as $\theta_*=\pi/2$, the functions $X(r)$ and $Y(\theta)$ constructed from Eq.~\eqref{eq:XYconstruct} are
\begin{equation}
X(r)=\Delta_r(r),
\qquad
Y(\theta)=1.
\label{eq:wormhole_XY}
\end{equation}
Using Eq.~\eqref{eq:constructLambda}, the separation multiplier is therefore
\begin{equation}
\Lambda(r,\theta)
=\frac{X(r)}{g^{rr}}
=\frac{Y(\theta)}{g^{\theta\theta}}
=\rho^2.
\label{eq:wormhole_Lambda}
\end{equation}
The determinant ratio in Eq.~\eqref{eq:Qconstruct} becomes
\begin{equation}
Q(r,\theta)=\frac{\sqrt{-g}}{\Lambda}
=\sin\theta\sqrt{\frac{\Delta_\phi(r)}{\Delta_r(r)}},
\quad
\partial_r\partial_\theta\ln|Q|=0.
\label{eq:wormhole_determinant_test}
\end{equation}
Thus, the determinant test \eqref{eq:dettest} is also satisfied. The corresponding radial and angular functions constructed from Eq.~\eqref{eq:FGconstruct} are
\begin{equation}
F(r)=\sqrt{\frac{\Delta_\phi(r)}{\Delta_r(r)}},
\qquad
G(\theta)=\sin\theta.
\label{eq:wormhole_FG}
\end{equation}

We next examine the Killing-sector components of the inverse metric. 
They are
\begin{subequations}
\label{eq:wormhole_killing_inverse}
\begin{align}
g^{tt}
&=-\frac{(r^2+a^2)^2-a^2\Delta_\phi\sin^2\theta}
{\rho^2\Delta_\phi},
\label{eq:wormhole_gtt}\\
g^{t\phi}
&=-\frac{a(r^2+a^2-\Delta_\phi)}
{\rho^2\Delta_\phi},
\label{eq:wormhole_gtphi}\\
g^{\phi\phi}
&=\frac{\Delta_\phi-a^2\sin^2\theta}
{\rho^2\Delta_\phi\sin^2\theta}.
\label{eq:wormhole_gphiphi}
\end{align}
\end{subequations}
After multiplying $\Lambda$ in Eq. \eqref{eq:wormhole_Lambda}, we can obtain the weighted inverse-metric components $K^{ij}=\Lambda g^{ij}~(ij=tt,\,t\phi,\,\phi\phi)$ as defined in Eq.~\eqref{eq:KABconstruct}. They can be further split into the following
\begin{equation}
K^{ij}=U_r^{ij}(r)+U_\theta^{ij}(\theta),
\qquad ij=tt,\,t\phi,\,\phi\phi,
\label{eq:wormhole_Udecomposition}
\end{equation}
where \begin{subequations}
\label{eq:wormhole_Us}
\begin{align}
U_r^{tt}
&=-\frac{(r^2+a^2)^2}{\Delta_\phi},
&
U_\theta^{tt}
&=a^2\sin^2\theta,
\label{eq:wormhole_Utt}\\
U_r^{t\phi}
&=-\frac{a(r^2+a^2)}{\Delta_\phi},
&
U_\theta^{t\phi}
&=a,
\label{eq:wormhole_Utphi}\\
U_r^{\phi\phi}
&=-\frac{a^2}{\Delta_\phi},
&
U_\theta^{\phi\phi}
&=\frac{1}{\sin^2\theta}.
\label{eq:wormhole_Uphiphi}
\end{align}
\end{subequations}
Clearly, all three components are additively separable into radial and angular functions.
Thus, the three Killing-sector tests specified in Eq.~\eqref{eq:addtest} are all satisfied.

Using the above functions, the radial and angular potentials in Eq.~\eqref{eq:Vconstruct} can be constructed as
\begin{subequations}
\label{eq:wormhole_Vs}
\begin{align}
V_r(r;\omega,m)
&=-\omega^2U_r^{tt}
+2\omega m U_r^{t\phi}
-m^2U_r^{\phi\phi}
\nonumber\\
&=\frac{\left[\omega(r^2+a^2)-am\right]^2}
{\Delta_\phi},
\label{eq:wormhole_Vr}\\
V_\theta(\theta;\omega,m)
&=-\omega^2U_\theta^{tt}
+2\omega m U_\theta^{t\phi}
-m^2U_\theta^{\phi\phi}
\nonumber\\
&=-\frac{\left(m-a\omega\sin^2\theta\right)^2}
{\sin^2\theta}.
\label{eq:wormhole_Vtheta}
\end{align}
\end{subequations}

We have now constructed all functions required by the massless separability theorem, namely $X,\,Y$ in Eq.~\eqref{eq:wormhole_XY}, $F,\,G$ in Eq.~\eqref{eq:wormhole_FG}, and $V_r,\,V_\theta$ in Eq.~\eqref{eq:wormhole_Vs}. Substituting these functions into Eqs.~\eqref{eq:twomassless}, we obtain the separated equations for the massless KG equation
\begin{subequations}
\label{eq:wormhole_separated_massless}
\begin{align}
&\frac{1}{F}
\frac{\dd }{\dd r}
\left(F\Delta_r\frac{\dd R}{\dd r}\right)
+\frac{\left[\omega(r^2+a^2)-am\right]^2}
{\Delta_\phi}R
=\kappa R,
\label{eq:wormhole_radial_massless}\\
&\frac{1}{\sin\theta}
\frac{\dd }{\dd \theta}
\left(\sin\theta\frac{\dd S}{\dd \theta}\right)
-\frac{\left(m-a\omega\sin^2\theta\right)^2}
{\sin^2\theta}S
=-\kappa S.
\label{eq:wormhole_angular_massless}
\end{align}
\end{subequations}

If the scalar field is massive, we further need to examine the additive separability condition \eqref{eq:massiveextra} for the multiplier $\Lambda$. From Eqs.~\eqref{eq:wormhole_Sigma} and \eqref{eq:wormhole_Lambda}, we have
\begin{equation}
\Lambda(r,\theta)=\rho^2
=r^2+a^2\cos^2\theta,
\label{eq:wormhole_Lambda_additive}
\end{equation}
which is clearly additively separable. 
Choosing the reference coordinate $r_*=r_+>2M$ so that we are on the coordinate patch outside the throat, the two functions in Eq. 
\eqref{eq:lambdasplitconstruct} are therefore
\begin{equation}
\lambda_r(r)=r^2-r_+^2,
\quad
\lambda_\theta(\theta)=r_+^2+a^2\cos^2\theta.
\label{eq:wormhole_lambda_components}
\end{equation}
Substituting these functions into Eqs.~\eqref{eq:twomassive}, we obtain the separated radial and angular equations for the massive KG equation
\begin{subequations}
\label{eq:wormhole_separated_massive}
\begin{align}
&\frac{1}{F}
\frac{\dd }{\dd r}
\left(F\Delta_r\frac{\dd R}{\dd r}\right)
+\left[
\frac{\left[\omega(r^2+a^2)-am\right]^2}
{\Delta_\phi}
-\mu_s^2r^2
\right]R\nonumber\\
&\hspace{5cm} =\kappa R,
\label{eq:wormhole_radial_massive}\\
&\frac{1}{\sin\theta}
\frac{\dd }{\dd \theta}
\left(\sin\theta\frac{\dd S}{\dd \theta}\right)
-\left[
\frac{\left(m-a\omega\sin^2\theta\right)^2}
{\sin^2\theta}\right.\nonumber\\
&\hspace{3cm} \left.
+\mu_s^2a^2\cos^2\theta
\right]S
=-\kappa S.
\label{eq:wormhole_angular_massive}
\end{align}
\end{subequations}

We note that the metric function $g_{rr}$ will diverge when $r\to 2M^+$. To eliminate this, we can do a coordinate transform from $r$ to $x$ such that $\dd r^2=\Delta_r(r(x))\dd x^2$, and the metric functions for the new coordinates are then $g^{xx}=g^{\theta\theta}=1/\rho^2$, which are finite around the throat. In the new coordinates,
\begin{align}
\Lambda(x)=r^2(x)+a^2\cos^2\theta
\end{align}
and it can be shown that the separation is still allowed in the new coordinate system. Therefore the separability of the KG equations in this spacetime, as well as the separated Eqs. \eqref{eq:wormhole_separated_massive}, can be established throughout the entire geometry.

The example in this subsection demonstrates that the proposed criteria can also be applied to rotating horizonless spacetimes. Our analysis shows that both massless and massive KG equations are completely multiplicatively separable in this rotating Lorentzian wormhole spacetime. In particular, this example illustrates that the existence of an event horizon is not necessary for the separability conditions derived in this work to be satisfied.

\subsection{A massless-separable and massive-nonseparable spacetime:
radial conformally rescaled Kerr-de Sitter spacetime}
\label{subsec:conformalkerr}

We next consider a radial conformal rescaling of the KdS metric. The conformal completion of KdS with $\Omega=L/r$ is given explicitly in Ref.~\citep{Kesavan2016}. An equivalent radial conformal choice, $\Omega=1/r$, is also used in Ref.~\citep{AshtekarBahrami2019}. Here $L$ denotes the de Sitter curvature radius. The metric in a Boyer-Lindquist-type coordinate takes the form
\begin{align}
g_{\mu\nu}^{\mathrm{KdS}}&\dd x^\mu\dd x^\nu=
 -\frac{\Delta_r}{\rho^2}
 \left(\dd t-\frac{a\sin^2\theta}{\Xi}\dd \phi\right)^2
 +\frac{\rho^2}{\Delta_r}\dd r^2
 \notag\\
 &+\frac{\rho^2}{\Delta_\theta}\dd \theta^2+\frac{\Delta_\theta\sin^2\theta}{\rho^2}
 \left(a\,\dd t-\frac{r^2+a^2}{\Xi}\dd \phi\right)^2,
 \label{eq:conformalkerrdsseed}
\end{align}
where
\begin{subequations}
\label{eq:conformalkerrdsdefs}
\begin{align}
 \rho^2&=r^2+a^2\cos^2\theta,\\
 \Delta_r&=(r^2+a^2)
 \left(1-\frac{r^2}{L^2}\right)-2Mr,\\
 \Delta_\theta&=1+\frac{a^2}{L^2}\cos^2\theta,\\
 \Xi&=1+\frac{a^2}{L^2}.
\end{align}
\end{subequations}
Here $M$ and $a$ are the mass and spin parameters, respectively. The conformally rescaled metric used in this application is
\begin{equation}
 g_{\mu\nu}
 =\Omega^2(r)g_{\mu\nu}^{\mathrm{KdS}},
 \qquad
 \Omega(r)=\frac{L}{r},
 \label{eq:conformalkerrds}
\end{equation}
where $L$ stands for some length scale. 
This conformal completion is regarded here as a metric in its own right for the purpose of testing separability of the minimally coupled KG equation. The following calculation is local on a regular coordinate patch where the metric is nondegenerate.

\subsubsection{Separation of massless KG equation}

The inverse metric and determinant of the conformal metric are found to be 
\begin{align}
 g^{rr}
 &=\frac{\Delta_r}{\Omega^2\rho^2},\, g^{\theta\theta}
 &=\frac{\Delta_\theta}{\Omega^2\rho^2},\, \sqrt{-g}
 &=\frac{\Omega^4\rho^2\sin\theta}{\Xi}.
 \label{eq:conformalkerrdscomponents}
\end{align}
Consequently, the ratio
\begin{equation}
 \frac{g^{rr}}{g^{\theta\theta}}
 =\frac{\Delta_r(r)}{\Delta_\theta(\theta)}
 \label{eq:conformalkerrdsratio}
\end{equation}
satisfies the factorization test \eqref{eq:ratiodifferential}. 
Choosing the reference point coordinate as $\theta_*=\pi/2$, the functions $X(r)$ and $Y(\theta)$ in Eq. \eqref{eq:XYconstruct} are
\begin{equation}
 X(r)=\Delta_r(r),
 \qquad
 Y(\theta)=\Delta_\theta(\theta).
 \label{eq:conformalkerrdsXY}
\end{equation}
Using the construction in Eq.~\eqref{eq:constructLambda}, the separation multiplier is obtained directly from the metric as
\begin{equation}
 \Lambda
 =\frac{X}{g^{rr}}
 =\frac{Y}{g^{\theta\theta}}
 =\Omega^2\rho^2.
 \label{eq:conformalkerrdsLambda}
\end{equation}
Combining Eqs. \eqref{eq:conformalkerrdscomponents} and \eqref{eq:conformalkerrdsLambda}, the determinant ratio 
\begin{equation}
 \frac{\sqrt{-g}}{\Lambda}
 =\frac{\Omega^2\sin\theta}{\Xi}
 \label{eq:conformalkerrdsdet}
\end{equation}
then satisfies the condition \eqref{eq:dettest}.
Using Eq. \eqref{eq:FGconstruct}, we can construct the functions
\begin{equation}
 F(r)=\frac{\Omega^2}{\Xi}=\frac{L^2}{\Xi r^2},
 \qquad
 G(\theta)=\sin\theta.
 \label{eq:conformalkerrdsFG}
\end{equation}

The $\Lambda$-weighted inverse Killing-sector components as defined in Eq. \eqref{eq:KABconstruct} are
\begin{subequations}
\label{eq:conformalkij}
\begin{align}
K^{tt}= \Lambda\,g^{tt}
 &=-\frac{(r^2+a^2)^2}{\Delta_r}
   +\frac{a^2\sin^2\theta}{\Delta_\theta},\\
K^{t\phi}= \Lambda\,g^{t\phi}
 &=-\frac{a\Xi(r^2+a^2)}{\Delta_r}
   +\frac{a\Xi}{\Delta_\theta},\\
K^{\phi\phi}= \Lambda\,g^{\phi\phi}
 &=-\frac{a^2\Xi^2}{\Delta_r}
   +\frac{\Xi^2}{\Delta_\theta\sin^2\theta}.
 \label{eq:conformalkerrdsKilling}
\end{align}
\end{subequations}
Clearly, each component is additively separable into $U^{ij}_r(r)$ and $U^{ij}_\theta(\theta)$ and therefore the test \eqref{eq:addtest} is also satisfied. 
Therefore all three separability tests for the massless KG equation are satisfied and the equation should be strictly separable.  

Using \eqref{eq:conformalkij}, we can construct the radial and angular potentials in Eq. \eqref{eq:Vconstruct} as
\begin{subequations}
\label{eq:conformalkerrdspotentials}
\begin{align}
 V_r(r;\omega,m)
 &=\frac{\bigl[\omega(r^2+a^2)-a\Xi m\bigr]^2}{\Delta_r},\\
 V_\theta(\theta;\omega,m)
 &=-\frac{\bigl[a\omega\sin^2\theta-\Xi m\bigr]^2}
 {\Delta_\theta\sin^2\theta}.
\end{align}    
\end{subequations}
They have exactly the same functional forms as the corresponding KdS potentials before conformal rescaling. The rescaling changes the radial first-derivative coefficient through $F=\Omega^2/\Xi$,
but does not change the separated Killing-sector potentials.

Substituting the functions in Eqs. \eqref{eq:conformalkerrdsXY}, \eqref{eq:conformalkerrdsFG} and \eqref{eq:conformalkerrdspotentials} into Eq. \eqref{eq:twomassless}, the massless KG equation is separated as
\begin{subequations}
 \label{eq:conformalkerrseparated}
\begin{align}
 \frac{1}{\Omega^2}
 \frac{\dd}{\dd r}\left[
 \Omega^2\Delta_r\frac{\dd R}{\dd r}\right]
 +\frac{\bigl[\omega(r^2+a^2)-a\Xi m\bigr]^2}{\Delta_r} R
 &=\kappa R,
 \label{eq:conformalkerrdsradialmassless}\\
 \frac{1}{\sin\theta}
 \frac{\dd}{\dd \theta}\left[
\sin(\theta)\Delta_\theta\frac{\dd S}{\dd \theta}\right]
 -\frac{\bigl[a\omega\sin^2\theta-\Xi m\bigr]^2}
 {\Delta_\theta\sin^2\theta} S
 &=-\kappa S,
 \label{eq:conformalkerrdsangularmassless}
\end{align}    
\end{subequations}
where $\kappa$ is the separation constant. 

\subsubsection{Failure of massive KG separability}

For a massive scalar field of mass $\mu_s$, the separability of its KG equation requires the additive test \eqref{eq:massivetest} to be satisfied. However, from Eq. \eqref{eq:conformalkerrdsLambda}, we immediately know
\begin{equation}
\partial_r\partial_\theta\Lambda
 =\frac{4L^2a^2\sin\theta\cos\theta}{r^3},
 \label{eq:conformalkerrdsobstruction}
\end{equation}
which is not identically zero for $a\ne0$ and general coordinates. Hence this rules out the complete multiplicative separation of the massive KG equation in this spacetime.

This example provides a conformally rescaled metric for which the massless minimally coupled KG equation separates but the massive equation does not. Using the same separability tests in Subsec. \ref{subsec:procedure}, one can show that in a simpler spacetime--namely the KdS spacetime itself (no conformal scaling), both the massless and massive KG equation would be separable; while if the conformal scaling function is worse (e.g. $\Omega^2=(1\pm l^2/\rho^2)^\nu~(\nu=3,4)$ \cite{ZhangModestoBambi2018}), neither massless nor massive KG equation would be separable. 

We also remind that the conformal transformations require care in the literature comparison. The conformally coupled scalar equation is conformally covariant and has its own separability results in rotating black-hole geometries \citep{GrayEtAl2020}. The separability of conformally coupled scalar equations does not, by themselves, establish separability of the \emph{minimally coupled} KG equations on an arbitrary conformally rescaled metric. 

\section{Conclusions and discussion}
\label{sec:conclusion}

We have presented practical criteria for complete multiplicative separability of the form \eqref{eq:ansatz} for the minimally coupled KG equation on a circular SAS spacetime. Four conditions characterize the massless equation: separability of the weighted radial and angular inverse components (Eqs. \eqref{eq:massless1} and \eqref{eq:massless2}), additive separability of the weighted inverse Killing sector (Eq. \eqref{eq:massless3}), and multiplicative separability of $\sqrt{-g}/\Lambda$ (Eq. \eqref{eq:massless4}). For a massive field, the multiplier must additionally be additively separable (Eq. \eqref{eq:massiveextra}). We then present in Sec. \ref{subsec:procedure} a practical and easy-to-implement procedure to test whether any given SAS metric satisfies the separability conditions specified in Theorems \ref{thm:massless} and \ref{thm:massive}. We remind that these conditions are local separability statements and should not be read as claims about global regularity, stability, energy conditions, or whether a chosen metric solves a given set of field equations.

We have illustrated the applicability of our criteria through three examples. In Subsec. \ref{subsec:RASN}, we showed that the RASN-BH spacetime admits separation of both massless and massive KG equations despite its asymptotically non-flat nature. In Subsec. \ref{subsec:rotatingwormhole}, we further demonstrated that both equations are separable in a rotating Lorentzian wormhole spacetime possessing no event horizon. Finally, in Subsec. \ref{subsec:conformalkerr}, we showed that a conformally rescaled KdS spacetime allows separation of the massless but not the massive KG equation. These examples emphasize that the criteria developed in this work do not presuppose asymptotic flatness, the existence of a BH horizon, or a particular gravitational theory.

The criteria derived in this work relate three issues that are often conflated: the symmetry reduction associated with stationarity and axisymmetry; the separability of the principal, HJ-type terms; and the full separability of the second-order KG operator. The first supplies conserved frequency and azimuthal number. These conserved quantities are built in the ansatz in Eq. \eqref{eq:ansatz}. 
The second constrains the inverse metric, and the third also constrains the determinant through the first-derivative terms and, for a massive scalar, constrains the multiplicative-separation multiplier through the mass term. These relations are seen from the proof of Theorem \ref{thm:massless} after Eq. \eqref{eq:masslesscriterion}. In this sense, the determinant condition is an essential part of the KG test rather than a cosmetic normalization.

The relation of separability condition to hidden symmetries deserves special emphasis. For many canonical metrics, separability of the geodesic equation and HJ equation arises from related Killing or conformal Killing tensors. However, the existence of a Killing tensor does not universally imply strict multiplicative separability of the minimally coupled KG equation in the same coordinates. 

Several extensions of this work are possible. First, the criteria studied in this work could be extended to coupled fields, charged scalars with gauge-covariant derivatives, and nonminimal curvature couplings. Scalar field equations for these cases contain additional terms that must be separated, and the minimally coupled scalar results above do not automatically extend to them. Second, a broader classification could incorporate $\mathcal{R}$-separability \cite{KalninsMiller1982,KalninsMiller1983}, as well as coordinate transformations that preserve the circular structure but mix the two orbit-space variables. Finally, approximate separability could be quantified by measuring the size and geometric dependence of the mixed-derivative residuals, allowing the test to support perturbative approximations for metrics whose exact wave equations do not separate.

\section*{Acknowledgements}

This work is supported by the Research Development Fund of Wuhan University. 

\appendix
\section{KSZ separability condition as a subclass}
\label{app:ksz}

This appendix compares the present separability criteria with that of Konoplya, Stuchl\'ik, and Zhidenko (the KSZ work) \citep{KonoplyaStuchlikZhidenko2018}. It is important to state the scope precisely. The KSZ result is a classification for asymptotically flat SAS black hole spacetimes with a compact event horizon, and it imposes a particular type of separation for the massive KG equation. It is not a classification of all SAS metrics, nor is its main result (Eq.~(22)) a massless-only criterion. Our result is local and applies without those global assumptions. The equivalence below concerns the overlapping class and the separation convention used in that work.

\subsection{The KSZ metric parametrization and separability conditions}

KSZ write the general circular SAS metric in a parametrization of the form \citep{KonoplyaStuchlikZhidenko2018}
\begin{align}
 \dd s^2=&-\frac{N^2-W^2(1-y^2)}{K^2}\dd t^2\notag\\
 &-2Wr(1-y^2)\dd t\,\dd \phi
 +K^2r^2(1-y^2)\dd \phi^2\notag\\
 &+\frac{\Sigma B^2}{N^2}\dd r^2
 +\frac{\Sigma r^2}{1-y^2}\dd y^2.
 \label{eq:KSZgeneral}
\end{align}
where $y=\cos\theta$. The functions $N,W,K,\Sigma,B$ initially depend on $r$ and $y$. The KG equation considered in that work is
\begin{equation}
 (\Box_g-\mu_s^2)\Phi=0.
 \label{eq:KSZKG}
\end{equation}
Under their asymptotic-flatness, horizon, and other stated assumptions, they show that the resulting class can be expressed through three radial functions $R_B(r)$, $R_\Sigma(r)$, and $R_M(r)$, with
\begin{subequations}\label{eq:KSZfamily}
\begin{align}
 B(r,y)=&R_B(r),\label{eq:KSZa}\\
 \Sigma(r,y)=&R_\Sigma(r)+\frac{a^2y^2}{r^2},\label{eq:KSZb}\\
 W(r,y)=&\frac{aR_M(r)}{r^2\Sigma(r,y)},\label{eq:KSZc}\\
 N^2(r,y)=&R_\Sigma(r)-\frac{R_M(r)}{r}+\frac{a^2}{r^2},
 \label{eq:KSZd}\\
 K^2(r, y) =& \frac{1}{\Sigma(r, y)} \left[ R_\Sigma^2(r) + R_\Sigma(r)\frac{a^2}{r^2} + \frac{a^2 R_M(r)}{r^3} \right. \notag\\
&\left. + \frac{a^2 y^2}{r^2} \left( R_\Sigma(r) - \frac{R_M(r)}{r} + \frac{a^2}{r^2} \right) \right]
\end{align}
\end{subequations}
where $a$ is some fixed rotation parameter. 
These are KSZ's Eqs.~(2) and (22) in the notation adapted to the present paper.

\subsection{KSZ conditions as a subclass satisfying Theorems \ref{thm:massless} and \ref{thm:massive}}

In the coordinates $(t,\,r,\,\theta,\,\phi)$, the metric~\eqref{eq:KSZgeneral} has
\begin{equation}
 g_{rr}=\frac{\Sigma B^2}{N^2},\quad g_{\theta\theta}=\Sigma r^2,
 \quad \sqrt{-g}=B\Sigma r^2\sin\theta.
 \label{eq:KSZmetriccomponents}
\end{equation}
For this metric, the ratio of the inverse meridional components defined in Eq. \eqref{eq:hdef} is
\begin{equation}
 \frac{g^{rr}}{g^{\theta\theta}}=\frac{r^2N^2}{B^2}
 =\frac{r^2R_\Sigma(r)-rR_M(r)+a^2}{R_B(r)^2},
 \label{eq:KSZratio}
\end{equation}
where the second equality follows by substituting Eq.~\eqref{eq:KSZfamily}. This ratio is radial, so the factorization in Eq. \eqref{eq:hsub} yields directly
\begin{subequations}
\begin{align}
    &X(r)=\frac{r^2R_\Sigma(r)-rR_M(r)+a^2}{R_B(r)^2},\\
    &Y(\theta)=1,
\end{align}    
\end{subequations}
so that the separability conditions \eqref{eq:massless1}-\eqref{eq:massless2} are satisfied. In addition, 
Eq.~\eqref{eq:constructLambda} derives
\begin{equation}
 \Lambda=\frac{Y}{g^{\theta\theta}}=r^2\Sigma
 =r^2R_\Sigma(r)+a^2\cos^2\theta.
 \label{eq:KSZLambda}
\end{equation}

The determinant condition \eqref{eq:massless4} is also satisfied by combining Eqs.~\eqref{eq:KSZmetriccomponents} and \eqref{eq:KSZLambda} and using Eq. \eqref{eq:KSZfamily}
\begin{equation}
 \frac{\sqrt{-g}}{\Lambda}=R_B(r)\sin\theta,
 \label{eq:KSZdet}
\end{equation}
so that one can assign 
\begin{align}
 F(r)=R_B(r),\quad G(\theta)=\sin\theta.
\end{align}

The remaining separation relation \eqref{eq:massless3} can also be checked using Eqs. \eqref{eq:KSZLambda} and \eqref{eq:KSZfamily}
\begin{subequations}
\begin{align} 
\Lambda g^{tt} &=-\frac{\bigl(r^2R_{\Sigma}+a^2\bigr)^2} {r^2N^2} +a^2\sin^2\theta,\\
\Lambda g^{t\phi} &=-\frac{aR_M}{rN^2},\\
\Lambda g^{\phi\phi} &=\frac{1}{\sin^2\theta} -\frac{a^2}{r^2N^2}. 
\end{align}
\end{subequations}
which clearly are all sums of radial and angular terms. 

Finally, Eq.~\eqref{eq:KSZLambda} is additively separable by letting
\begin{align}
\lambda_r=r^2R_\Sigma(r),\quad \lambda_\theta=a^2\cos^2\theta,
\end{align}
satisfying the extra massive field separation condition \eqref{eq:massiveextra}. 

The KSZ family of metrics therefore satisfies all conditions of Theorems~\ref{thm:massless} and \ref{thm:massive} and is a subclass of the metrics allowed by our conditions. The separability conditions found in the current work, however, are more general than their conditions in Eq. \eqref{eq:KSZfamily}. KSZ derive Eq.~\eqref{eq:KSZfamily} after imposing asymptotic flatness and a spherical event horizon. Here, as shown in Subsecs. \ref{subsec:RASN} and \ref{subsec:conformalkerr}, we do not require the spacetime to be asymptotically flat, or it has to have a event horizon. Therefore, a metric satisfying our local conditions need not meet the global hypotheses specified by KSZ, and therefore need not be represented by Eq.~\eqref{eq:KSZfamily}. 

\section{Separation in previously studied examples}
\label{subsec:flatfamily}

In this appendix, we present the separation of variables in some previously well-known spacetimes, including the Kerr, KN, and KS spacetimes. There are the standard asymptotically flat examples for which both the massless and massive KG equation are separable.

The metrics of these spacetimes can be written uniformly as 
\begin{align} 
\dd s^2=&-\frac{\Delta}{\Sigma} (\dd t-a\sin^2\theta \dd\phi)^2+\frac{\sin^2\theta}{\Sigma} \left[a \dd t-R(r)\dd\phi\right]^2\nonumber\\
&+\frac{\Sigma}{\Delta}\dd r^2 +\Sigma \dd\theta^2, \label{eq:kknksmetric}\end{align}
where $\Sigma(r,\,\theta)=R(r)-a^2\sin^2\theta$ with $\Delta(r)$ and $R(r)$ for the Kerr, KN and KS spacetimes given respectively by
\begin{subequations}
\begin{align}
&R_{\mathrm{K}}=r^2+a^2, \quad \Delta_{\mathrm{K}}=r^2-2Mr+a^2,\\
&R_{\mathrm{KN}}=r^2+a^2, \quad\Delta_{\mathrm{KN}}= r^2-2Mr+a^2+Q^2,\\
&R_{\mathrm{KS}}=r(r+r_0)+a^2, \quad\Delta_{\mathrm{KS}}=r(r+r_0)-2Mr+a^2,\nonumber\\
&\hspace{4cm} r_0=\frac{Q^2}{M}.
\end{align}    
\end{subequations}

Applying the metric \eqref{eq:kknksmetric} to Theorem \ref{thm:massless}, we can show that the functions involved in Eqs. \eqref{eq:masslesscriterion} are
\begin{subequations}
\begin{align}
&\Lambda=\Sigma,\qquad X(r)=\Delta(r),\qquad Y(\theta)=1;\\
&U_r^{\phi\phi}(r)=-\frac{a^2}{\Delta(r)},\quad U_\theta^{\phi\phi}(\theta)=\frac{1}{\sin^2\theta},\\
&U_r^{t\phi}(r)=-\frac{aR(r)}{\Delta(r)},\quad U_\theta^{t\phi}(\theta)=a,\\
&U_r^{tt}(r)=-\frac{R^2(r)}{\Delta(r)},\quad U_\theta^{tt}(\theta)=a^2\sin^2\theta;\\
&F(r)=1,\quad G(\theta)= \sin \theta.
\end{align}    
\end{subequations}
The functions required for the separability of massive field in Theorem \ref{thm:massive} are given for the Kerr and KN spacetimes by 
\begin{align}
\lambda_r(r)=r^2,\qquad \lambda_\theta(\theta)=a^2\cos^2\theta
\end{align}
and for the KS spacetime by 
\begin{align} 
\lambda_r(r)=r^2+r r_0,\qquad \lambda_\theta(\theta)=a^2\cos^2\theta. 
\end{align}

These functions show that all Kerr, KN and KS spacetimes allow the separation of variables in both minimally coupled massless and massive KG equations.

\end{document}